\documentclass[conference]{IEEEtran}
\usepackage{amsmath,amssymb,amsthm}
\usepackage{graphicx}
\usepackage{booktabs}
\usepackage{url}
\newtheorem{proposition}{Proposition}
\newcommand{\fracLo}{5\,\%}
\newcommand{\lossLoRange}{11--22\,\%}
\newcommand{\ampLoRange}{2.8--5.0}
\newcommand{\lossDefRange}{5--9\,\%}
\newcommand{\ampDefRange}{1.5--1.9}
\newcommand{\ampMaxDay}{9.2}
\newcommand{\ampMaxDayCI}{6.5--12.3}
\newcommand{\dayGreedyTwentyNone}{86}
\newcommand{\defCutRange}{44--96\,\%}
\newcommand{\defCutCount}{25}
\newcommand{\cleanChange}{+0.02 to +0.24\,\%}
\newcommand{\clipFireRate}{4.3}
\newcommand{\Mdef}{0.5--0.8 of a block}
\newcommand{\fTenA}{1.9--2.3}
\newcommand{\injTenA}{2.6--3.1}
\newcommand{\ctrlNoneRange}{1.9--5.1}
\newcommand{\ctrlDefRange}{1.4--1.9}
\newcommand{\lossNoneA}{1.7--3.0}
\newcommand{\lossDefA}{1.0--1.1}
\newcommand{\edgeRange}{1.4--1.5}
\newcommand{\rampNone}{1.3--1.4}
\newcommand{\rampDef}{1.4--1.6}
\newcommand{\stealthMax}{5.1\,\%}
\newcommand{\mechXnight}{68}
\newcommand{\mechXdawn}{58}
\newcommand{\mechRhoDay}{63}
\newcommand{\mechAllMin}{83}
\newcommand{\mechAllMax}{94}
\newcommand{\lockTwenty}{36}
\newcommand{\lockThirty}{27}
\newcommand{\lockNight}{0.1}
\newcommand{\lockDef}{7}
\newcommand{\dayTwentyPred}{3.5 [3.1, 3.9]}

\begin{document}
\title{Controller-Poisoning Denial-of-Service Attacks\\and Defenses for Adaptive Free-Space\\Quantum Key Distribution}
\author{\IEEEauthorblockN{Murtuza Lemonwala and Laxima Niure Kandel}
\IEEEauthorblockA{Department of Electrical Engineering and Computer Science\\
Embry-Riddle Aeronautical University, Daytona Beach, FL, USA\\
lemonwam@my.erau.edu, niurekal@erau.edu}}
\maketitle

\begin{abstract}
Adaptive controllers let quantum key distribution (QKD) track changing free-space links by choosing each block's dimension, acceptance thresholds and key length from the public data of earlier blocks. Because every block remains a fixed-length protocol, a wrong channel model costs key but never secrecy. We show that an eavesdropper can make the model wrong on purpose. By disturbing a few blocks, she poisons the controller's turbulence estimate and recalibration, and it then runs the clean blocks that follow with pessimistic settings. On a simulated aircraft-to-ground high-dimensional QKD link, against a published finite-key feed-forward controller left unchanged, disturbing \fracLo\ of blocks removes \lossLoRange\ of the key per pass, \ampLoRange\ times the key of the disturbed blocks themselves. A light source aimed at the receiver suffices, and a 10\,\% partial intercept already doubles its own cost. A linear-response model built from single-block impulse responses predicts the amplification from the controller's memory, and reveals a daytime \emph{dimension lock-out}: one disturbed block can keep the controller off a good dimension for the rest of the pass. We propose bounded updates on the turbulence and count estimates: they keep the security argument, fire \clipFireRate\ times per clean 160-block pass at no measurable key cost, reduce an attacker's per-block influence to that of an honest fluctuation, remove \defCutRange\ of the excess loss, and cut amplification to \ctrlDefRange\ for every one of six controller designs tested. Secrecy is never at risk; availability is, and adaptive QKD must be designed for it.
\end{abstract}


\section{Introduction}
Quantum key distribution (QKD) over free-space links must cope with turbulence, background light and changing geometry. High-dimensional (HD) encodings tolerate more noise than qubits~\cite{Cerf2002,Sheridan2010,Erhard2020}, but the best dimension changes over a pass~\cite{Bulla2023,Ecker2021}. Adaptive controllers therefore set protocol parameters from recent public data, from decoy intensities~\cite{WangLo2019,OptiQKD2026} to the measurement dimension itself~\cite{FFDC2026}. When every block's parameters are fixed from earlier public data, each block is an ordinary fixed-length protocol and composable security follows from sequential composition~\cite{FFDC2026,PortmannRenner2022}: a wrong channel model costs key, not security.

This paper asks what happens when the eavesdropper, Eve, makes the model wrong on purpose. QKD protects secrecy; it does not protect availability. Eve can always deny key by blocking or dazzling the link~\cite{Price2020,Krelina2023,Simmons2023,Gozzard2021}, but continuous denial is costly and conspicuous. An adaptive controller offers a cheaper lever: it learns from the blocks Eve disturbs and applies the lesson to the blocks she leaves alone. This is data poisoning~\cite{Biggio2012} of a feedback controller: corrupting the data a system learns from, so that it misbehaves later on clean inputs. Classical rate adaptation in Wi-Fi has the same weakness: a jammer that hits a few frames can drive the sender to its lowest rate~\cite{Noubir2011,Orakcal2014}.

\emph{Contributions.}
(i) We define controller-poisoning attacks on adaptive QKD and the amplification factor $\mathcal{A}$, the key lost per pass divided by the key of the disturbed blocks. (ii) Against a published HD-QKD feed-forward controller~\cite{FFDC2026}, unchanged, on its own simulated airborne link, we measure $\mathcal{A}$ for nine attacks, including partial intercepts, light injection and a defense-aware attacker. (iii) A linear-response model predicts $\mathcal{A}$ from single-block impulse responses, and an ablation locates the poisoned updates. (iv) A bounded-update defense keeps the security argument, limits each block's influence to that of an honest fluctuation (Proposition~\ref{prop:bound}), and holds across six controller designs. To our knowledge, availability attacks on adaptive QKD controllers have not been studied before. (We use ``poisoning'' to avoid confusion with EPR steering.)

\section{Related work}
\emph{Adaptive QKD.} Learning-based controllers tune QKD parameters online~\cite{WangLo2019,OptiQKD2026}; feed-forward control extends this to the HD measurement dimension with finite-key security~\cite{FFDC2026}. A recent survey notes that a learned component can itself become an attack surface and calls adversarially robust ML for QKD open~\cite{AlMohammed2026}.
\emph{Adaptive eavesdroppers.} Reinforcement-learning attackers that watch announced error rates gain information while evading detection~\cite{Bagunu2026,Mordarski2026}. A minimax game prices key erosion from undetected attacks against a protocol with fixed settings~\cite{Mohamed2026}. Per-basis tests against a trusted calibration detect intrusions but assume the baseline stays valid~\cite{Rosales2026}. None targets the controller that sets the protocol's parameters.
\emph{Denial of service.} QKD can be denied by raising the error rate~\cite{Price2020}, by optical jamming of free-space receivers~\cite{Simmons2023,Krelina2023}, or by ground-based lasers scattering off satellites~\cite{Gozzard2021}. These works study the disturbed time slots; we study the leverage an adaptive controller adds afterwards.

\section{System and threat model}\label{sec:model}
\subsection{Link and controller}
We use the airborne link and controller of~\cite{FFDC2026} without change. An aircraft at 3\,km altitude passes a ground station for 160\,s; each 1\,s block is a two-basis entanglement-based HD-QKD protocol in orbital-angular-momentum modes, $d\in\{2,4,8,16\}$, with finite-key length from an entropic uncertainty relation~\cite{Tomamichel2012,Bradler2016}. Turbulence follows Kolmogorov phase screens on a Hufnagel--Valley profile with log-normal fluctuations; night, dawn and day differ in turbulence and background light. After each block the controller (i) inverts the observed error rate to a turbulence estimate $\hat x$ and a signal count $\hat S$, (ii) updates an exponentially weighted spread $\sigma$ of $\ln\hat x$ (weight 0.2), (iii) updates per-dimension recalibration factors $\rho_d$ from observed versus forecast errors (weight 0.3), and (iv) picks the dimension, thresholds and key length that maximise expected key over pessimism levels $\hat x e^{z\sigma}$. The parameters are announced before the next block runs.

\subsection{Adversary}
Eve acts on blocks she chooses, in one of three ways. (a) \emph{Intercept-resend} of a fraction $f$ of signal photons in a random one of the two bases raises each basis error rate from $e$ to $e+f[(d-1)/(2d)-e/2]$. (b) \emph{Light injection}: a source aimed at the receiver adds accidental coincidences with uniformly random outcomes, here $\lambda$ times the signal. This is the cheapest attack on a free-space link~\cite{Simmons2023}, needs no access to the beam, and to the controller looks like turbulence. (c) \emph{Attenuation} of the signal, here to 30\,\%. Eve sees all public announcements, so she can replicate the controller's state. She cannot alter the authenticated classical channel or the users' devices. Her budget is the share $p$ of blocks she disturbs; her goal is to reduce the key per pass. Secrecy is out of reach: each block's parameters are a function of earlier public data, so the composition argument of~\cite{FFDC2026} holds under any attack.

\subsection{Metrics}
Each pass is run clean (key $K_0$) and attacked (key $K$) on the same channel realisation and random draws. The \emph{direct} loss $K_{\rm dir}$ is the clean key of the disturbed blocks, what deleting them would cost. The amplification factor is $\mathcal{A}=(K_0-K)/K_{\rm dir}$; $\mathcal{A}=1$ means disturbed blocks cost only themselves, and the \emph{excess} loss is $K_0-K-K_{\rm dir}$. We sum over 50 passes per scenario (the passes of~\cite{FFDC2026}) and give 95\,\% bootstrap intervals over passes.

\section{Attacks}\label{sec:attacks}
\emph{Random}, \emph{periodic} and \emph{greedy} schedules disturb a share $p$ of blocks with full intercept-resend ($f=1$); the greedy attacker, using public data only, hits a block when its announced key length is in the top part of those announced so far. \emph{Partial} and \emph{injection} attacks use the random schedule with $f<1$ or with light injection. \emph{Ramp} bursts disturb five consecutive blocks with $f=0.2,\dots,1$; the \emph{edge} attacker, aimed at the defense below, disturbs five consecutive blocks each with the smallest $f$ that pushes $\hat x$ to the top of the public clip band, using knowledge of the true channel. \emph{Sub-threshold} attacks keep every block's errors 2.5 standard deviations below its announced thresholds, so nothing aborts.

\section{A linear-response model of amplification}\label{sec:theory}
Let one block $j$ be disturbed and all others clean, and let $\Delta_k$ be the resulting key loss in block $j+k$, so $\Delta_0\le K_j$. If disturbed blocks are spaced further apart than the controller's memory, losses add, and
\begin{equation}
\mathcal{A}\approx 1+M,\qquad M=\frac{\sum_{k\ge1}\mathbb{E}[\Delta_k]}{\mathbb{E}[K_j]},\label{eq:lin}
\end{equation}
where $M$ is the \emph{memory cost}: the clean key that one disturbed block destroys in later blocks. We estimate $\Delta_k$ by disturbing one block at a time, at every fourth position of a pass, and summing the loss to the end of the pass (25 passes per scenario). Eq.~\eqref{eq:lin} predicts $\mathcal{A}$ at small $p$; at larger $p$, disturbed blocks fall inside each other's memory, and $\mathcal{A}$ falls below $1+M$.

\section{Defense: bounded updates}\label{sec:defense}
A disturbed block reaches the controller only through public statistics: its inverted turbulence $\hat x_j$, signal count $\hat S_j$ (referred to the source, so independent of $d$) and error ratios. We bound their effect. If $|\ln\hat x_j-\ln\hat x^{\rm acc}_{j-1}|>c\,\sigma_{j-1}$, $\hat x_j$ is clipped to that band; likewise $\hat S_j$ with its own exponentially weighted spread $\sigma^S$. A block that trips either clip does not update $\rho_d$. Clipped values feed the trackers. We chose $c=2.5$ on ten held-out passes per scenario (seeds 100--109), not used in the evaluation.

\begin{proposition}[Security and bounded influence]\label{prop:bound}
(a) With bounded updates, every block's parameters remain a deterministic function of the public transcript of earlier blocks, so the composable security of~\cite{FFDC2026} is unchanged. (b) Whatever Eve does to block $j$, the controller's $\hat x$, $\sigma$, $\hat S$ and $\sigma^S$ after block $j$ equal those that an honest block would produce whose turbulence and count lie within factors $e^{\pm c\sigma_{j-1}}$ and $e^{\pm c\sigma^S_{j-1}}$ of the previous accepted values.
\end{proposition}
\begin{proof}
(a) Clipping and the trackers use only earlier public data. (b) Clipping maps any observation into the band, every value in the band is the inversion of some honest observation, and the trackers depend on the clipped values alone.
\end{proof}
\noindent Part (b) reduces Eve's per-block power to that of an honest $c\sigma$ fluctuation. It leaves her two levers: the disturbed block's own key, and $\rho_d$ on blocks that stay inside the band.

\section{Results}\label{sec:results}
\begin{figure*}[t]
\centering
\includegraphics[width=\textwidth]{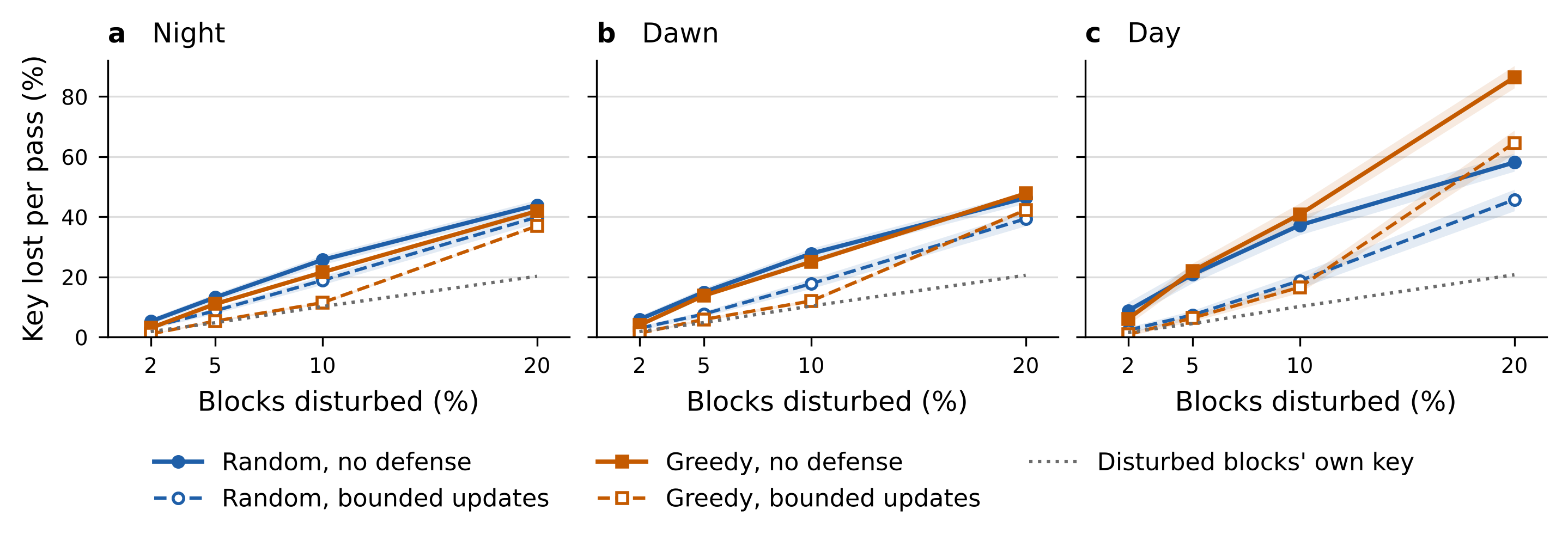}
\caption{Key lost per pass versus the share of blocks disturbed by full intercept-resend, without and with bounded updates. Each point sums 50 passes; bands are 95\,\% bootstrap intervals. Dotted: the disturbed blocks' own clean key (random schedule). Losses are relative to each controller's own clean key.}\label{fig:loss}
\end{figure*}

\begin{table}[t]
\caption{Amplification $\mathcal{A}$ with 5\,\% of blocks disturbed, 50 passes per scenario. N: no defense; B: bounded updates. $\mathcal{A}=1$: disturbed blocks cost only themselves.}\label{tab:amp}
\centering\small
\setlength{\tabcolsep}{3.5pt}
\begin{tabular}{@{}lcccccc@{}}
\toprule
 & \multicolumn{2}{c}{Night} & \multicolumn{2}{c}{Dawn} & \multicolumn{2}{c}{Day}\\
Attack & N & B & N & B & N & B \\
\midrule
Random & 2.8 & 1.8 & 3.1 & 1.6 & 4.6 & 1.6 \\
Periodic & 3.1 & 1.9 & 3.5 & 1.7 & 4.8 & 1.6 \\
Greedy & 3.3 & 1.6 & 3.5 & 1.5 & 5.0 & 1.5 \\
Light injection ($\lambda=1$) & 2.8 & 1.8 & 3.1 & 1.6 & 4.6 & 1.6 \\
Attenuation (30\,\%) & 1.7 & 1.1 & 1.7 & 1.1 & 3.0 & 1.0 \\
Ramp & 1.4 & 1.6 & 1.4 & 1.6 & 1.3 & 1.4 \\
Edge (defense-aware) & 1.4 & 1.4 & 1.4 & 1.5 & 1.4 & 1.5 \\
\midrule
Clean key (Mbit/pass) & 215.1 & 215.1 & 153.7 & 153.9 & 48.4 & 48.5 \\
\bottomrule
\end{tabular}
\end{table}

\subsection{Disturbed blocks cost more than themselves}
Against the unchanged controller, disturbing \fracLo\ of blocks with random, periodic or greedy bursts costs \lossLoRange\ of the key per pass, \ampLoRange\ times the disturbed blocks' own key (Fig.~\ref{fig:loss}, Table~\ref{tab:amp}). Amplification peaks in daylight, where half of all blocks deliver no key and the rest carry it; at 2\,\% of daytime blocks the greedy attacker reaches $\mathcal{A}=\ampMaxDay$ (95\,\% CI \ampMaxDayCI). At 20\,\% of daytime blocks it removes \dayGreedyTwentyNone\,\% of the key.

\begin{figure*}[t]
\centering
\includegraphics[width=\textwidth]{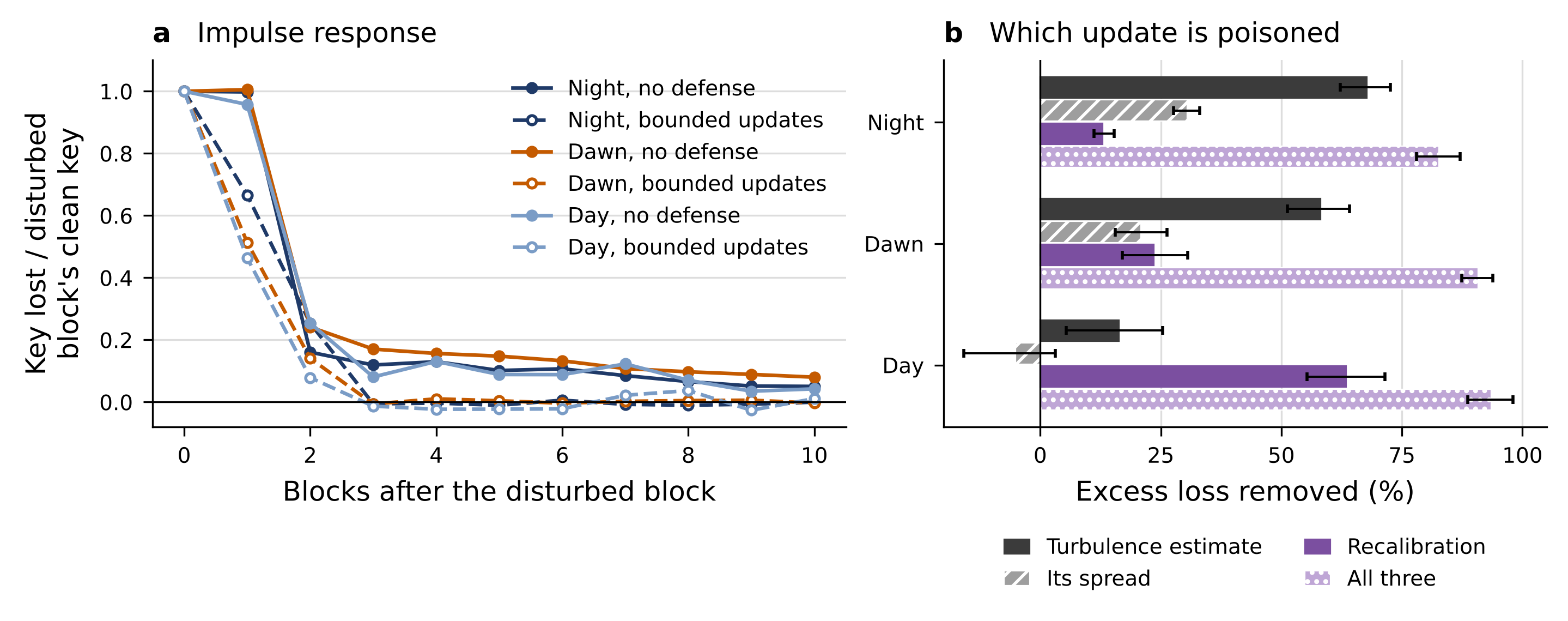}
\caption{(a) Key lost in the blocks after one fully intercepted block, relative to that block's clean key (350 events per scenario, blocks 20--140). Without the defense the next block is lost almost entirely and the controller stays pessimistic for many blocks; with it, the effect ends within two blocks. (b) Share of the excess loss removed when attacked blocks are hidden from one controller update (random, 5\,\% of blocks, no defense). Error bars: 95\,\% bootstrap intervals.}\label{fig:mech}
\end{figure*}

\subsection{Why: the controller's memory}
Fig.~\ref{fig:mech}a shows the impulse response. After one disturbed block, the undefended controller loses almost all of the next block's key and 10--25\,\% of each block's key for many blocks after. Table~\ref{tab:model} compares Eq.~\eqref{eq:lin} with the measured amplification. At night and dawn the model holds. In daylight, a 20-block window would predict only \dayTwentyPred: the loss runs to the end of the pass. The cause is a \emph{dimension lock-out}. A disturbed block inflates the recalibration factor $\rho_d$ of the dimension in use; the controller then avoids that dimension, so $\rho_d$ is never corrected. \lockTwenty\,\% of daytime events still run a different dimension 20 blocks later and \lockThirty\,\% after 30, against \lockNight\,\% at night. With the loss counted to the end of the pass, the model's interval overlaps the measured one in every scenario. The ablation (Fig.~\ref{fig:mech}b) shows which updates carry the memory: the turbulence estimate at night and dawn (\mechXnight\,\% and \mechXdawn\,\% of the excess loss), and the recalibration factors in daylight (\mechRhoDay\,\%). Hiding attacked blocks from all three updates removes \mechAllMin--\mechAllMax\,\%.

\begin{figure}[t]
\centering
\includegraphics[width=\columnwidth]{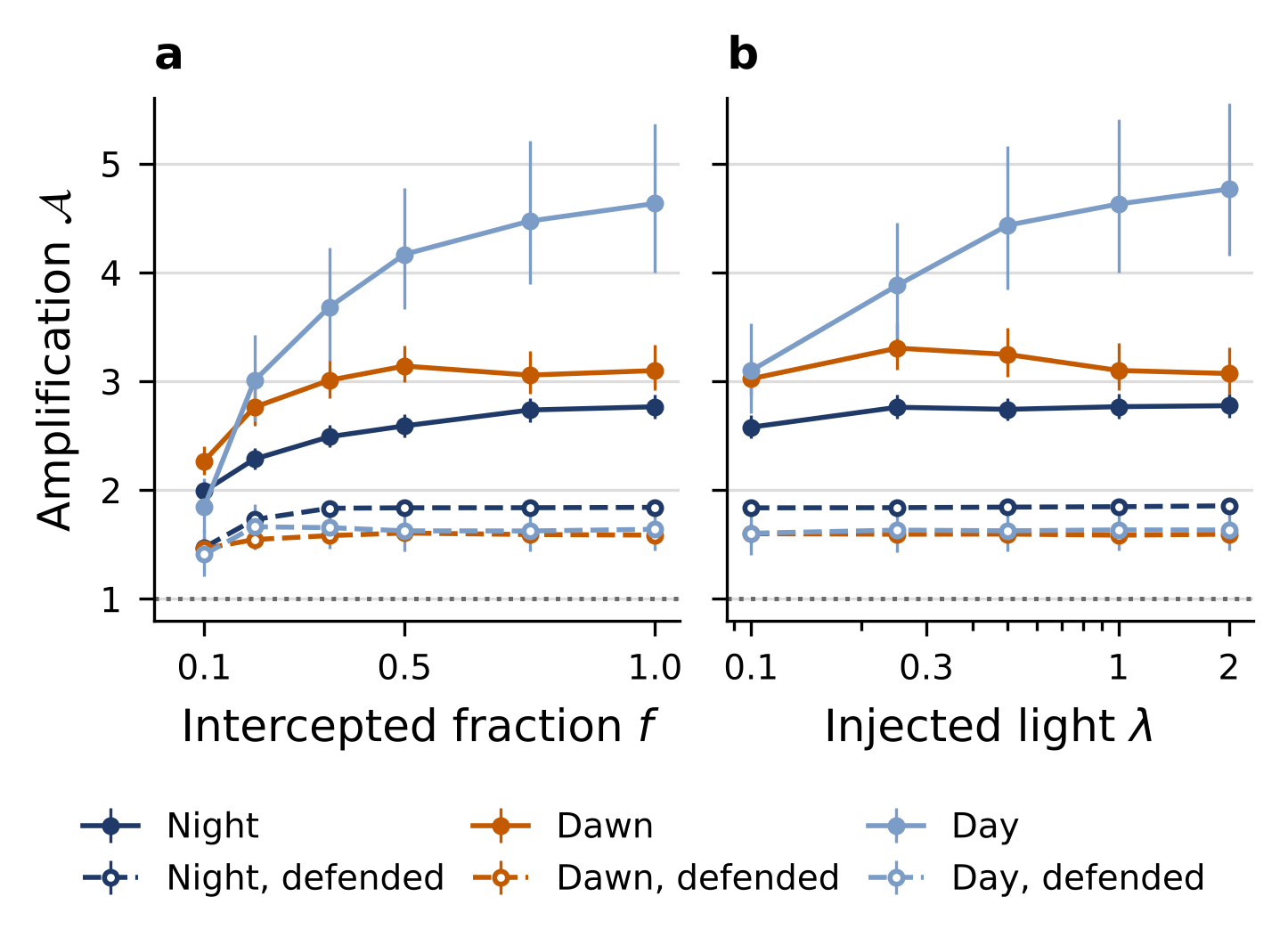}
\caption{Amplification on 5\,\% of blocks (random schedule), 50 passes per scenario, without (solid) and with (dashed) bounded updates. (a) Partial intercept-resend of a fraction $f$ of photons. (b) Light injection of $\lambda$ times the signal in random-outcome coincidences. 95\,\% bootstrap intervals over passes.}\label{fig:real}
\end{figure}

\subsection{Weak and cheap disturbances suffice}
Fig.~\ref{fig:real} shows that Eve needs neither full interception nor access to the beam. Intercepting only $f=0.1$ of the photons already gives $\mathcal{A}={}$\fTenA, and light injection equal to a tenth of the signal gives $\mathcal{A}={}$\injTenA. Such disturbances look like a patch of strong turbulence, so they cannot be told apart from weather on one link. Strong disturbances saturate: at $f=1$ or $\lambda\ge1$ the inverted turbulence hits the edge of the controller's model, so intercept-resend and light injection leave identical aftermaths (Table~\ref{tab:amp}).

\begin{table}[t]
\caption{Linear-response model, $1+M$ from single-block impulse responses (loss counted to the end of the pass, 25 passes), versus measured amplification on 2\,\% of blocks (random schedule, 50 passes). 95\,\% bootstrap intervals over passes.}\label{tab:model}
\centering\small
\setlength{\tabcolsep}{3pt}
\begin{tabular}{@{}lcccc@{}}
\toprule
 & \multicolumn{2}{c}{No defense} & \multicolumn{2}{c}{Bounded updates}\\
 & Model & Measured & Model & Measured \\
\midrule
Night & 2.9 [2.8, 3.1] & 2.8 [2.7, 3.0] & 1.8 [1.7, 1.9] & 1.8 [1.7, 2.0] \\
Dawn & 3.5 [3.3, 3.7] & 3.2 [3.0, 3.4] & 1.6 [1.5, 1.7] & 1.6 [1.4, 1.8] \\
Day & 4.3 [3.5, 5.2] & 5.6 [4.2, 7.6] & 1.5 [1.3, 1.7] & 1.5 [1.0, 1.9] \\
\bottomrule
\end{tabular}
\end{table}

\begin{table}[t]
\caption{Amplification for six controller designs: random full intercept-resend on 5\,\% of blocks, 30 passes per scenario. N: no defense; B: bounded updates.}\label{tab:ctrl}
\centering\small
\setlength{\tabcolsep}{3.5pt}
\begin{tabular}{@{}lcccccc@{}}
\toprule
 & \multicolumn{2}{c}{Night} & \multicolumn{2}{c}{Dawn} & \multicolumn{2}{c}{Day}\\
Controller & N & B & N & B & N & B \\
\midrule
Adaptive $d$, recalibrated~\cite{FFDC2026} & 2.8 & 1.9 & 3.2 & 1.6 & 5.1 & 1.6 \\
Adaptive $d$, risk-aware & 2.6 & 1.9 & 2.6 & 1.6 & 2.6 & 1.8 \\
Adaptive $d$, naive & 1.9 & 1.8 & 2.1 & 1.6 & 2.1 & 1.7 \\
Fixed $d=4$, recalibrated & 2.8 & 1.8 & 3.0 & 1.7 & 3.8 & 1.9 \\
Fixed $d=8$, recalibrated & 2.8 & 1.8 & 3.0 & 1.7 & 4.2 & 1.8 \\
Fixed $d=16$, recalibrated & 2.8 & 1.9 & 2.9 & 1.6 & 4.4 & 1.4 \\
\bottomrule
\end{tabular}
\end{table}

\subsection{The lever is adaptation itself}
Table~\ref{tab:ctrl} repeats the random attack on five other controller designs: fixed dimensions $d=4,8,16$ with recalibration, and adaptive dimension with a naive or a risk-aware planner without recalibration. Every one is amplified (undefended $\mathcal{A}={}$\ctrlNoneRange), so the weakness lies in learning from public block data, not in dimension switching. Recalibration makes it worse in daylight, through the lock-out above; even the memoryless naive planner pays about one extra block. Bounded updates bring every design to $\mathcal{A}={}$\ctrlDefRange.

\subsection{Defense}
Bounded updates fired \clipFireRate\ times per clean 160-block pass and changed clean key by \cleanChange; every 95\,\% interval includes zero. Against random, periodic and greedy bursts on up to 10\,\% of blocks they remove \defCutRange\ of the excess loss (at least half in \defCutCount\ of 27 settings); at \fracLo\ of blocks the loss falls to \lossDefRange\ (Fig.~\ref{fig:loss}). The memory cost falls to \Mdef, and the daytime lock-out falls from \lockTwenty\,\% to \lockDef\,\% of events, because outlier blocks no longer update $\rho_d$ (Fig.~\ref{fig:mech}a, Table~\ref{tab:model}); $\mathcal{A}$ falls to \ampDefRange\ (Table~\ref{tab:amp}). The residual is mostly the next block, planned from an estimate moved by up to $c\sigma$, as Proposition~\ref{prop:bound} allows. The defense also cuts amplification for partial intercepts and light injection (Fig.~\ref{fig:real}), and for attenuation ($\mathcal{A}$ from \lossNoneA\ to \lossDefA).

\subsection{Attacks aimed at the defense}
The edge attacker, which knows the clip band and the true channel, reaches only $\mathcal{A}={}$\edgeRange\ with or without the defense: a bounded push per block leaves less memory than one strong block. Ramp bursts give $\mathcal{A}={}$\rampNone\ undefended and \rampDef\ defended: the one attack that gains slightly from the defense, though it stays weaker than a plain burst. Sub-threshold attacks, which trip no alarm, cost at most \stealthMax\ of the undefended key even at 20\,\% of blocks, because the controller's statistical margins absorb them. Among the attacks we tried, the strongest against the defended controller remains a plain random or greedy burst.

\section{Discussion and limits}
\emph{Secrecy versus availability.} No attack here weakens security; each block is still a fixed-length protocol chosen in advance~\cite{FFDC2026}. The cost is availability, which the proof never promised. The more a controller learns per block, the more one disturbed block teaches it the wrong lesson; its memory cost $M$ is the quantity to minimise against an adversary, alongside expected key against weather.
\emph{Why not detect Eve?} Intercept-resend and injected light are indistinguishable from depolarising noise in the announced statistics, so one link cannot tell a disturbed block from a bad patch of sky. Bounded updates sidestep the question: they limit what any block, honest or not, can teach the controller.
\emph{Design rules.} Report the memory cost $M$ of any adaptive QKD controller, measured to the end of a pass; clip every estimate it learns from; never let an outlier block update slow states such as recalibration, and refresh states of unused options, or one bad block can lock an option out.
\emph{Limits.} The link is simulated with the assumptions of~\cite{FFDC2026}: thin-screen turbulence, trusted devices, representative geometry and background. Injected light is modelled as uniformly random coincidences in the signal window; detector saturation and blinding are out of scope. The defense's width $c$ was tuned on held-out passes of the same simulator. Our attacker search is not exhaustive: a learning attacker that optimises against the defended controller may do better than the attacks tried. An optical testbed is the next step.

\section{Conclusion}
Adaptive QKD controllers keep keys secret under any attack, but an eavesdropper who disturbs a few blocks, even with a lamp, can poison them into wasting the clean blocks that follow. On a simulated airborne HD-QKD link, \fracLo\ of disturbed blocks cost \lossLoRange\ of the key. The amplification is set by the controller's memory, which a linear-response model captures. Bounded updates keep the security argument, cost nothing in clean conditions, and cap each block's influence at that of an honest fluctuation. Availability deserves the same design care in adaptive QKD that secrecy already receives.

\bibliographystyle{IEEEtran}
\bibliography{refs}
\end{document}